\documentclass[reprint,nobalancelastpage,twocolumn,floatfix,amsmath,amssymb,aps,prx,showpacs,longbibliography,superscriptaddress]{revtex4-1}
\usepackage{graphicx}
\usepackage{xcolor}
\usepackage{siunitx}
\usepackage{hyperref}
\usepackage[normalem]{ulem}
\usepackage{amsmath}
\usepackage{bm}
\graphicspath{{figures/}}
\usepackage{xcolor}

\newcommand{\inlineapp}[1]{\par\addvspace{\medskipamount}\refstepcounter{subsection}\noindent\textit{Appendix \Alph{subsection}: #1}---\ignorespaces}
\definecolor{revisionblue}{RGB}{0,83,190}
\begin{document}
\title{Chemically sustained turbulence in active emulsions}

\author{Yuxuan Lai}
\affiliation{Advanced Materials Thrust, The Hong Kong University of Science and Technology (Guangzhou), Guangzhou 511453, China}

\author{David Zwicker}
\email{david.zwicker@ds.mpg.de}
\affiliation{Max Planck Institute for Dynamics and Self-Organization, Am Faßberg 17, 37077 Göttingen, Germany}

\author{Jiaxing Yuan}
\email{jiaxingyuan@hkust-gz.edu.cn}
\affiliation{Advanced Materials Thrust, The Hong Kong University of Science and Technology (Guangzhou), Guangzhou 511453, China}
\affiliation{The Hong Kong University of Science and Technology, Clear Water Bay, Hong Kong SAR, China}

\date{December 23, 2026}

\begin{abstract}
The interplay between active chemical reactions, phase separation, and hydrodynamics drives rich nonequilibrium dynamics in active emulsions. Using simulations of a reactive Cahn--Hilliard--Navier--Stokes model, we investigate how these dynamics emerge and are energetically organized across inertial regimes. In three dimensions, we find chemically sustained turbulence with higher flow speeds and distinct droplet morphologies compared with two dimensions, while increasing inertia reorganizes interfacial flow topology. Energy budgets identify capillary work as the energetic bridge linking chemical reactions to fluid motion. Most of the energy is dissipated by diffusivity, and little is transferred to the flow, yet their scale-by-scale organization changes qualitatively: capillary work balances viscous dissipation at weak inertia, whereas stronger inertia induces bidirectional capillary energy exchange and predominantly forward advective transfer accompanied by a weak inverse-cascade branch. The spectral overlap of energy exchange, redistribution, and dissipation distinguishes these flows from classic Kolmogorov turbulence, revealing how reaction--interface--hydrodynamics coupling sustains active turbulence.
\end{abstract}
\maketitle

The competition between phase separation and active chemical reactions gives rise to many nonequilibrium phenomena~\cite{cates2018,weber2019,zwicker2022,glotzer1994,zwicker2015}.  Whereas phase separation minimizes interfacial free energy through domain growth toward thermodynamic equilibrium~\cite{onuki2002phase} and shapes the organization of polymers and biomolecules~\cite{lu2026macromolecular} , active chemical reactions sustain composition gradients and drive the system out of equilibrium. Their interplay can suppress Ostwald ripening and produce lifelike behaviors, including droplet division, liquid-shell formation, and interfacial instabilities~\cite{glotzer1994,zwicker2015,zwicker2017,bauermann2023,seyboldt2018}. Beyond their fundamental interest in nonequilibrium soft matter physics, these dynamics provide a physical framework for understanding intracellular organization and protocell behavior~\cite{zwicker2017,hyman2014,berry2018,bauermann2022}.

The dynamics of chemically active phase-separating systems become particularly complex when coupled to hydrodynamics. Chemical reactions modify the local composition, creating gradients that generate capillary stresses and drive fluid motion. The resulting flow advects the composition field and in turn deforms interfaces. Hydrodynamic transport is known to govern domain growth in passive phase separation~\cite{hohenberg1977,siggia1979,bray2002,sanmiguel1985,kendon2001,lowengrub1998,Yuan2023Mechanical,tateno2025impact}, and its coupling to chemical reactions further enriches nonequilibrium morphologies~\cite{seyboldt2018,huo2003,huo2004,datt2026}. This nonlinear feedback raises a fundamental question: how does chemical driving, which acts on the composition field rather than directly on fluid momentum, generate and sustain flows?

Previous studies have shown that turbulence-like dynamics can emerge in active fluids---including dense bacterial suspensions, active nematics, and active-scalar mixtures---even at low Reynolds numbers~\cite{marchetti2013,wensink2012,dunkel2013,sanchez2012,giomi2015,alert2020,alert2022,tiribocchi2015,padhan2024,yuan2024colloid}. Vortex lattices can break down into turbulence in confined active nematics~\cite{doostmohammadi2017onset} or emerge through turbulent energy transfer in a minimal active-fluid model~\cite{james2018turbulence}. In chemically active emulsions, recent work has demonstrated spontaneous flow and spatiotemporal chaos in two dimensions in the Stokes limit~\cite{datt2026}. However, three-dimensional hydrodynamics permits vortex stretching and tilting, while fluid inertia introduces nonlinear advective momentum transport~\cite{frisch1995,alexakis2018}, both of which can fundamentally alter the feedback between fluid motion and interfacial dynamics. Moreover, unlike classic turbulence driven directly by mechanical forcing~\cite{kolmogorov1941,frisch1995}, chemically sustained flows receive kinetic energy indirectly through evolving interfaces. Although spectral energy fluxes have been studied in single-phase active turbulence~\cite{slomka2017,mukherjee2023} and interfacial energy exchange has been examined in externally stirred binary-fluid turbulence~\cite{perlekar2014,perlekar2019,crialesi2022,pan2026}, how chemical power is channeled into fluid motion via interfaces and how inertia reorganizes the resulting energy exchange across scales remain open questions. Resolving these questions is essential for establishing principles of energy transfer and spatiotemporal self-organization in active multiphase systems where chemical reactions, interfaces, and hydrodynamics are coupled.

In this Letter, to understand how reactions drive hydrodynamic flows, we perform numerical simulations of a reactive Cahn--Hilliard--Navier--Stokes model in two and three dimensions across inertial regimes. We find that, unlike in two dimensions, chemically sustained turbulence persists across inertial regimes in three dimensions, while increasing inertia reorganizes interfacial flow topology. This contrast arises because three-dimensional hydrodynamics enhances flow speeds and qualitatively alters droplet morphologies, accompanied by vortex stretching that is absent in two dimensions. By deriving coupled free-energy and kinetic-energy budgets for the phase and flow fields, we identify capillary work as the energetic link between chemical reactions and fluid motion. Although most of the chemical power is dissipated by diffusion and only a small fraction is transferred to the flow, the underlying scale-by-scale energy pathways change qualitatively with inertia: at weak inertia, capillary work balances viscous dissipation across scales, whereas stronger inertia induces bidirectional capillary energy exchange alongside predominantly forward advective transfer and a weak inverse-cascade branch. The resulting spectral overlap of kinetic-energy exchange, redistribution, and dissipation precludes classic Kolmogorov scaling~\cite{kolmogorov1941,frisch1995} despite turbulence-like dynamics. Our work establishes how chemical driving, coupled with hydrodynamics and interfacial capillary work, generates and organizes multiphase turbulence even at low Reynolds numbers.

To study incompressible binary chemically active emulsions, we start from Model H~\cite{cates2018,hohenberg1977} and incorporate a reversible chemical reaction $A\rightleftharpoons B$ into the composition dynamics~\cite{datt2026}, using Ginzburg--Landau free energy to describe phase separation~\cite{cates2018,bray2002}. Following the nondimensionalization in Ref.~\cite{datt2026}, the governing equations read
\begin{subequations}
\label{eqn:pdes}
\begin{align}
    \mathrm D_t\phi &=\nabla^2\mu-R(\phi-m)\;,
 \label{eq:v2_nd_ch}\\
    \frac{1}{2\mathrm{Sc}}\mathrm D_t\bm v
 &=-\nabla p+\nabla^2\bm v-H\phi\nabla\mu\;,
 \label{eq:v2_nd_ns}
\end{align}
\end{subequations}
where $\mathrm D_t=\partial_t+\bm v\cdot\nabla$ denotes the material derivative. The composition order parameter is~$\phi$, the chemical potential is $\mu=-\phi+\phi^3-\nabla^2\phi$, and the pressure $p$ enforces incompressibility of the fluid velocity $\bm v$, $\nabla\cdot\bm v=0$. We assume constant mobility, mass density $\rho$, and dynamic viscosity $\eta$. The dimensionless parameters $R$, $H$, and $m$ control the chemical reaction rate, hydrodynamic coupling strength, and composition asymmetry, respectively. The Schmidt number $\mathrm{Sc}=\nu/D=\eta/(\rho D)$, with kinematic viscosity $\nu$ and diffusivity $D$, represents the ratio of the P\'eclet to Reynolds numbers; in reference units of length~$\ell=w/\sqrt{2}$ (with interface width $w$), time~$\tau=w^2/D$, and velocity $U_0=\ell/\tau$, it also sets the reference Reynolds number $\mathrm{Re}_0=U_0\ell/\nu=\ell^2/(\nu\tau)=1/(2\mathrm{Sc})$. 

We solve Eqs.~\eqref{eqn:pdes} using staggered-grid finite differences and pressure projection on periodic domains of side $256\sqrt{2}$ in two and three dimensions of size $512^2$ and $256^3$, respectively. The coupled fields are advanced using adaptive Runge--Kutta time integration. Each simulation is initialized from a uniformly mixed state $\phi=m=-0.2$ with small random perturbations.
Motivated by the spatiotemporal chaos reported by Datt et al.~\cite{datt2026} in two-dimensional chemically active emulsions in the Stokes limit, we choose $H=500$ and $R=0.04$ to investigate how dimensionality and fluid inertia modify this complex dynamical regime. We thus vary $\mathrm{Sc}$ from $100$ down to $0.01$ to increase the role of inertia. To characterize the resulting three-dimensional flow, we define the droplet Reynolds number as $\mathrm{Re}_D=\langle u_i d_{D,i}\rangle_N/(2\mathrm{Sc})$, where $u_i$ is the speed of droplet $i$ relative to the mean flow, $d_{D,i}$ is its equivalent-volume sphere diameter, and $\langle\cdot\rangle_N$ denotes an average over isolated droplets. We obtain $\mathrm{Re}_D\approx0.07$, $4$, and $95$ for $\mathrm{Sc}=100$, $1$, and $0.01$, respectively (Fig.~S1 in the Supplemental Material~\cite{supplemental}).
Although molecular emulsions typically lie in the large-$\mathrm{Sc}$ (weak-inertia) regime, extending $\mathrm{Sc}$ to $0.01$ captures low-viscosity regimes and enables a systematic investigation of how fluid inertia regulates capillary and advective energy pathways.

\begin{figure}[tbp]
    \centering
    \includegraphics[width=\columnwidth]{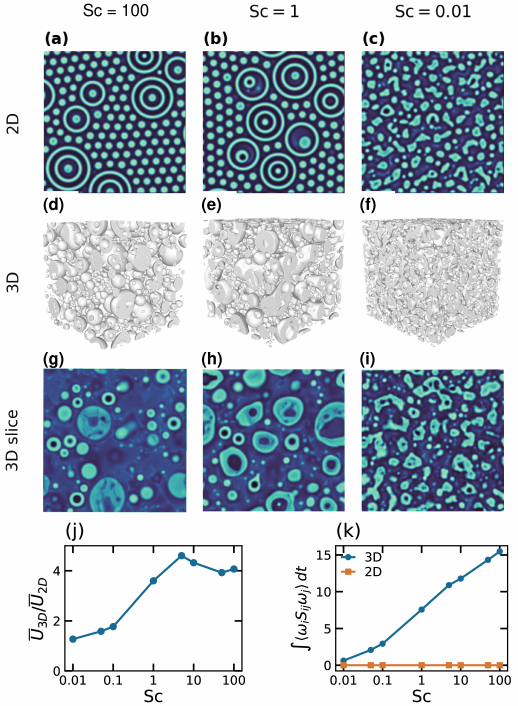}
    \caption{\textbf{Dimensionality and inertia govern morphology, flow speed, and vortex stretching.}
    (a)--(i) Composition patterns in $\phi$ at $t=9750$ for $H=500$, $R=0.04$, and $m=-0.2$ across $\mathrm{Sc}=100$, $1$, and $0.01$ (columns): (a)--(c) 2D fields, (d)--(f) 3D droplet interfaces, and (g)--(i) central cross-sectional slices of the 3D fields.
    (j) Ratio of the time-averaged mean flow speeds in 3D and 2D, $\bar{U}_{\mathrm{3D}}/\bar{U}_{\mathrm{2D}}$, versus $\mathrm{Sc}$.
    (k) Time-integrated mean vortex stretching $\int \langle \omega_i S_{ij} \omega_j \rangle\,dt$ versus $\mathrm{Sc}$ in 3D and 2D.
    All time averages and integrals are evaluated over $1000 \le t \le 9750$.}
    \label{fig:dimensionality}
\end{figure}

To understand how dimensionality and inertia affect pattern formation, we compare droplet morphologies and time-averaged mean flow speeds in two and three dimensions across $\mathrm{Sc}$.
In two dimensions, $\mathrm{Sc}=100$ and $1$ support persistently growing target patterns, as previously reported in the Stokes limit~\cite{datt2026}, whereas at $\mathrm{Sc}=0.01$ these organized structures give way to fragmented, elongated domains. In three dimensions, the morphology at $\mathrm{Sc}=0.01$ resembles its two-dimensional counterpart [Fig.~\ref{fig:dimensionality}(c)]; however, at $\mathrm{Sc}=100$ and $1$, target patterns vanish and are replaced by short-lived domains that rapidly deform and break up [Fig.~\ref{fig:dimensionality}(a)--(i)]. Unlike target patterns~\cite{datt2026}, these distorted morphologies closely resemble experimental observations~\cite{tanaka1995,li2026morphogenesis}.
Moreover, mean flow speeds are consistently higher in three dimensions than in two [Fig.~\ref{fig:dimensionality}(j)], and the overall increase of this ratio with $\mathrm{Sc}$ points to an interplay between dimensionality and inertia.
Taken together, we thus find that the previously reported target patterns disappear in three-dimensional systems or when inertia matters.

To interpret the dimensional differences in flow speed, we examine the dynamics of the vorticity $\bm\omega=\nabla\times\bm v$.
Taking the curl of Eq.~\eqref{eq:v2_nd_ns} yields
\begin{equation}
 \mathrm{D}_t\bm\omega=(\bm\omega\cdot\nabla)\bm v
 +2\mathrm{Sc}\nabla^2\bm\omega+2\mathrm{Sc}\bm g\;,
 \label{eq:v2_vorticity}
\end{equation}
where $\bm g=-H\nabla\phi\times\nabla\mu$ is the curl of the capillary force, which reveals that capillary forces generate vorticity through the misalignment of composition and chemical-potential gradients in two and three dimensions.

Three-dimensional flows additionally permit vortex stretching and tilting via the term $(\bm\omega\cdot\nabla)\bm v$, which vanishes in two dimensions.
To see this more clearly, we consider the local enstrophy $\frac12 |\bm\omega|^2$.
Taking the scalar product of Eq.~\eqref{eq:v2_vorticity} with $\bm\omega$ yields
\begin{equation}
    \tfrac12 \mathrm{D}_t|\bm\omega|^2=\bm\omega\cdot\bm S\bm\omega+2\mathrm{Sc}\,\bm\omega\cdot(\nabla^2\bm\omega+\bm g)\;,
 \label{eq:v2_local_enstrophy}
\end{equation}
where $S_{ij}=\frac12(\partial_jv_i+\partial_iv_j)$ is the rate-of-strain tensor.
The term $\bm\omega\cdot\bm S\bm\omega$ describes vortex stretching (since vortex tilting only reorients $\bm\omega$ without changing its magnitude) and a positive value signifies enstrophy amplification by stretching. The derivation and explicit decomposition into stretching and tilting are provided in the Supplemental Material~\cite{supplemental}.
Indeed, Fig.~\ref{fig:dimensionality}(k) shows that the time-integrated vortex stretching is positive in three dimensions and increases with $\mathrm{Sc}$.
This trend parallels both the generally increasing ratio of three-dimensional to two-dimensional mean flow speeds [Fig.~\ref{fig:dimensionality}(j)] and the more pronounced morphological contrast at weaker inertia [Fig.~\ref{fig:dimensionality}(a)--(i)], indicating that vortex stretching contributes to the dimensional differences in flow strength and droplet morphology, particularly in the weak-inertia regime (large $\mathrm{Sc}$).

\begin{figure}[tbp]
    \centering
    \includegraphics[width=\columnwidth]{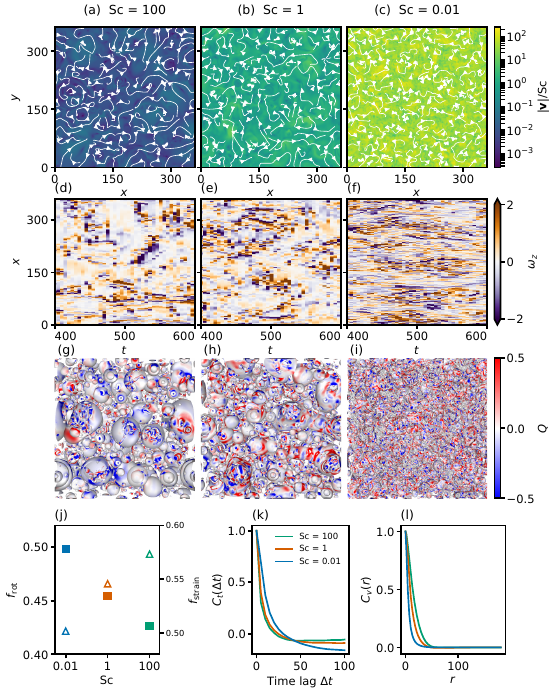}
    \caption{\textbf{Fluid inertia reorganizes flow structure, interfacial topology, and velocity correlations in 3D active emulsions.}
    (a)--(c) Central-plane flow fields for $\mathrm{Sc}=100$, $1$, and $0.01$. White streamlines show the in-plane velocity, and the shared color scale denotes the normalized three-component speed $|\bm v|/\mathrm{Sc}$.
    (d)--(f) Space--time diagrams of the signed vorticity $\omega_z$ in units of its root-mean-square value for each case along the fixed central line $y=L_y/2$, $z=L_z/2$.
    (g)--(i) Droplet interfaces colored by the local $Q$-criterion, with red ($Q>0$) and blue ($Q<0$) denoting rotation- and strain-dominated regions, respectively.
    (j) Interfacial area fractions of rotation-dominated regions $f_{\mathrm{rot}}$ ($Q>0$, filled squares, left axis) and strain-dominated regions $f_{\mathrm{strain}}$ ($Q<0$, open triangles, right axis) versus $\mathrm{Sc}$.
    (k) Temporal velocity autocorrelation $C_t(\Delta t)$ at time lag~$\Delta t$ evaluated at fixed spatial probes.
    (l) Spatial velocity correlation $C_v(r)$.}
    \label{fig:velocity_memory}
\end{figure}

Next, we investigate how inertia reorganizes flow structures. We characterize the central-plane flow fields corresponding to Fig.~\ref{fig:dimensionality}(g)--(i) via streamline visualizations and velocity correlations.
Figures~\ref{fig:velocity_memory}(a)--(c) show that distinct vortical structures persist across all inertial regimes and become progressively smaller as $\mathrm{Sc}$ decreases.
This shift toward finer flow structures at stronger inertia is confirmed by a decreasing spatial correlation length [Fig.~\ref{fig:velocity_memory}(l)].
In contrast, Fig.~\ref{fig:velocity_memory}(k) shows that temporal correlations decay more slowly at smaller $\mathrm{Sc}$, revealing that stronger inertia reduces spatial coherence while enhancing temporal persistence.

To understand how the detailed flow structures evolve in time, we examine the
 signed vorticity $\omega_z$ along the fixed central line $y=L_y/2,\ z=L_z/2$.
The space-time diagrams shown in Fig.~\ref{fig:velocity_memory}(d)--(f) exhibit strong spatiotemporal disorder for all three cases. In contrast, the passive emulsion ($R=0$,  $\mathrm{Sc}=100$) exhibits smooth, slowly evolving flows (Fig.~\ref{fig:passive_comparison} in Appendix~\ref{app:passive_comparison} and Movie~S1~\cite{supplemental}). 
These complex vortical flow structures and the spatiotemporal disorder imply that chemical reactions can sustain turbulence in active emulsions, unlike classic turbulence, which requires a strong inertial effect or high Reynolds number.

We hypothesize that reactions drive turbulence via droplet interfaces.
To test this, we characterize the local flow topology at droplet interfaces using the $Q$-criterion~\cite{hunt1988}, $Q=\frac12(W_{ij}W_{ij}-S_{ij}S_{ij})$, where $W_{ij}=\frac12(\partial_j v_i-\partial_i v_j)$ and $S_{ij}=\frac12(\partial_j v_i+\partial_i v_j)$ are the antisymmetric and symmetric parts of the velocity-gradient tensor, respectively. Regions with $Q>0$ correspond to rotation-dominated flow, whereas $Q<0$ indicates strain-dominated flow.
As fluid inertia increases, the interfacial fraction associated with rotation-dominated flow increases while that associated with strain-dominated flow decreases [Fig.~\ref{fig:velocity_memory}(g)--(i) and Fig.~\ref{fig:velocity_memory}(j)]. This shift coincides with smaller vortices and more fragmented droplets, suggesting that inertia reorganizes flow structure and droplet morphology by shifting the balance between strain- and rotation-dominated interfacial flows.

To identify how chemical reactions sustain fluid motion, we examine the energy flow in detail. 
The phase-field free energy $\mathcal F=\langle-\frac12\phi^2+\frac14\phi^4+\frac12|\nabla\phi|^2\rangle$ and the kinetic energy $\mathcal K=\langle|\bm v|^2\rangle/(4\mathrm{Sc}H)$ evolve as
\begin{subequations}
\label{eq:dissipation}
\begin{align}
\frac{\mathrm d\mathcal F}{\mathrm dt}
&=\underbrace{-R\langle\mu(\phi-m)\rangle}_{\mathcal P_R}
-\underbrace{\langle|\nabla\mu|^2\rangle}_{\mathcal D_\phi}
+\underbrace{\langle\phi\bm v\cdot\nabla\mu\rangle}_{-\mathcal I}\;,
\label{eq:v2_global_phase}\\
\frac{\mathrm d\mathcal K}{\mathrm dt}
&=\underbrace{-\langle\phi\bm v\cdot\nabla\mu\rangle}_{\mathcal I}
-\underbrace{\frac{2}{H}\langle S_{ij}S_{ij}\rangle}_{\mathcal D_\nu}\;,
\label{eq:v2_global_kinetic}
\end{align}
\end{subequations}
where $\langle\cdot\rangle$ denotes a volume average; see details in Supplemental Material~\cite{supplemental}. 
These equations reveal that chemical reactions supply free energy at rate $\mathcal P_R$, while diffusion and viscosity dissipate energy at rates $\mathcal D_\phi$ and $\mathcal D_\nu$, respectively. Capillary work $\mathcal I$ transfers energy between the composition and flow fields and therefore cancels in the total energy budget. 
In all cases we investigated, most of the chemical power is dissipated by diffusion, while a smaller fraction is transferred to the flow through capillary work and dissipated by viscosity (Fig.~\ref{fig:combined_budget} in Appendix~\ref{app:global_budget}).
However, the two dissipation channels differ spatially: diffusive dissipation is localized at droplet interfaces, whereas viscous dissipation extends throughout the system (Fig.~\ref{fig:flow_slices} in Appendix~\ref{app:dissipation}).

\begin{figure}[tbp]
    \centering
    \includegraphics[width=\columnwidth]{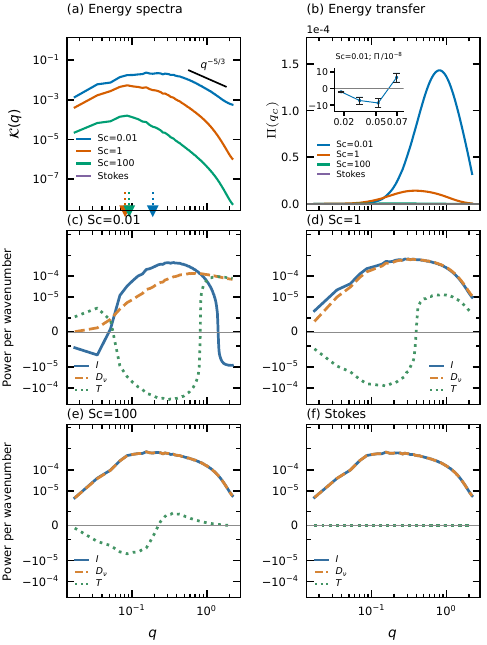}
    \caption{\textbf{Fluid inertia reorganizes spectral energy exchange and cross-scale advective transfer.}
    (a) Kinetic-energy spectra $\mathcal K(q)$ across inertial regimes, with the black line indicating the Kolmogorov reference slope $q^{-5/3}$. Downward triangles mark the characteristic droplet wavenumbers obtained from volume-weighted droplet diameters.
    (b) Cumulative advective kinetic-energy flux $\Pi(q_c)$; positive and negative values denote forward and inverse transfer, respectively. Error bars in the inset show pointwise 95\% confidence intervals from eight blocks of duration $1093.75$ each over $1000\le t\le9750$.
    (c)--(f) Spectral kinetic-energy budgets---capillary work $I(q)$, viscous dissipation $D_\nu(q)\ge 0$, and nonlinear advective transfer $T(q)$ (in units of power per wavenumber)---for (c) $\mathrm{Sc}=0.01$, (d) $\mathrm{Sc}=1$, (e) $\mathrm{Sc}=100$, and (f) the Stokes limit.
    }
    \label{fig:energy_scales_interface}
\end{figure}

Our results suggest that kinetic energy is generated by gradients in capillary stress at droplet interfaces, and then dissipated by viscosity.
Since these two processes happen at different scales, energy needs to be redistributed by advection.
To resolve this, we examine the spectral kinetic-energy budget,
\begin{equation}
 \partial_t\mathcal K(q)=I(q)+T(q)-D_\nu(q)\;,
 \label{eq:v2_spectral_budget}
\end{equation}
where $\mathcal K(q)$ denotes kinetic energy, $I(q)$ is the signed capillary work, and $D_\nu(q)\geq 0$ is the viscous dissipation, all as functions of wavenumber~$q$ (details in Supplemental Material~\cite{supplemental}).
Moreover, $T(q)$ describes the redistribution of kinetic energy between wavenumber shells by nonlinear advection, with $T(q)>0$ and $T(q)<0$ indicating energy gain and loss, respectively, and $\int_0^\infty T(q)\,\mathrm{d}q=0$. Positive and negative $I(q)$ indicate energy transfer into and out of the flow, respectively.

To test whether droplet sizes set characteristic scales of fluid motion, we define the characteristic droplet wavenumber $q_D=2\pi/d_D$, where $d_D$ is the volume-weighted mean equivalent-sphere diameter of the droplets. Indeed, Fig.~\ref{fig:energy_scales_interface}(a) shows that the dominant flow scale in the kinetic-energy spectra is comparable to the droplet diameter, further confirming that interfacial capillary forcing drives the flow.


The spectral energy balance allows us to identify the scale-dependent energy pathways: At weak inertia and in the Stokes limit, Fig.~\ref{fig:energy_scales_interface}(e)--(f) shows that Eq.~\eqref{eq:v2_spectral_budget} reduces in the statistical steady state to a direct balance, $I(q)\simeq D_\nu(q)$, consistent with vanishing  nonlinear advective transfer in the Stokes limit.
This observation confirms that chemically sustained turbulent flows can persist without significant inertial redistribution of kinetic energy across scales.

In the opposite limit of strong inertia, energy transfer across scales becomes relevant.
At $\mathrm{Sc}=1$, capillary work injects kinetic energy across scales, while nonlinear advection transfers it from larger to smaller scales [Fig.~\ref{fig:energy_scales_interface}(d)], akin to the standard energy cascade~\cite{frisch1995}. At $\mathrm{Sc}=0.01$, capillary work predominantly injects energy at the intermediate droplet scale, and, surprisingly, moves kinetic energy back into the composition field at both larger and smaller scales [Fig.~\ref{fig:energy_scales_interface}(c)]. Fluid inertia therefore reorganizes not only the advective redistribution of kinetic energy within the flow, but also the scale-dependent exchange between the composition and flow fields. Rather than acting as a prescribed external forcing, capillary work thus functions as a self-consistent, bidirectional energy-exchange mechanism.

However, the kinetic-energy spectra shown in Fig.~\ref{fig:energy_scales_interface}(a) exhibit no clear Kolmogorov $q^{-5/3}$ scaling, despite the presence of complex vortical flows and spatiotemporal disorder. This absence arises because capillary energy exchange, nonlinear advective transfer, and viscous dissipation overlap across wavenumbers [Fig.~\ref{fig:energy_scales_interface}(c)--(f)], rather than separating into distinct injection, inertial, and dissipation ranges as in classic K41 theory~\cite{kolmogorov1941,frisch1995}.

Interestingly, we observe transfer to both larger and smaller scales for large inertia [Fig.~\ref{fig:energy_scales_interface}(c)]. 
We quantify the net advective transfer through the cumulative kinetic-energy flux across a cutoff wavenumber $q_c$, $\Pi(q_c)=-\int_0^{q_c} T(q)\,\mathrm{d}q$.
Figure~\ref{fig:energy_scales_interface}(b) shows that the forward energy flux increases with fluid inertia, indicating stronger nonlinear redistribution of kinetic energy. At $\mathrm{Sc}=0.01$, the mean flux is negative at the three lowest nonzero cutoffs, with all three pointwise 95\% confidence intervals lying below zero [Fig.~\ref{fig:energy_scales_interface}(b), inset]. At the same $\mathrm{Sc}$, inverse transfer persists across several values of $H$ and $R$ (Fig.~S2 in the Supplemental Material~\cite{supplemental}). Doubling the box size leaves the direction of the low-wavenumber transfer unchanged, confirming that the inverse-cascade branch is robust against finite-size effects (Fig.~S3 in the Supplemental Material~\cite{supplemental}).
This weak inverse-cascade branch arises from the interplay between inertial upscale transfer and large-scale capillary absorption. At $\mathrm{Sc}=0.01$, droplet fragmentation shifts the capillary injection scale $q_D$ to higher wavenumbers, opening a multi-droplet range ($q < q_D$) into which nonlinear advection transfers kinetic energy ($T(q) > 0$). In single-phase three-dimensional turbulence, weak large-scale viscous damping leaves this upscaled energy with no effective sink, so large-scale modes simply equilibrate with negligible net inverse flux~\cite{alexakis2018}. In active emulsions, however, the stationary spectral balance $\Pi(q_c) = \int_0^{q_c} [I(q) - D_\nu(q)]\,\mathrm{d}q$ shows that negative capillary work ($I(q) < 0$) acts as an effective large-scale sink [Fig.~\ref{fig:energy_scales_interface}(c)]: Large-scale flows deform droplet interfaces against surface tension, converting upscaled kinetic energy back into interfacial free energy and thereby sustaining a net stationary inverse flux.

Together, these results establish a coherent picture of chemically sustained turbulence in active emulsions: Chemical activity injects free energy into the composition field, where interfacial diffusive fluxes dissipate most of the input and reshape droplets, while deformed interfaces generate capillary stresses that transfer energy to the flow. Fluid inertia reorganizes both the scale-by-scale energy pathways and the interfacial flow topology: at weak inertia, capillary work directly balances viscous dissipation across scales and interfacial flows are predominantly strain-dominated; as inertia strengthens, the spectral balance shifts to bidirectional capillary exchange alongside predominantly forward advective transfer and a weak inverse-cascade branch, while the interfacial balance tilts from strain- to rotation-dominated flow, yielding smaller vortical structures and more fragmented, distorted droplets. Moreover, our comparison between two and three dimensions demonstrates that vortex stretching is essential for sustaining these turbulent states across inertial regimes, underscoring the necessity of three-dimensional modeling. More broadly, these findings clarify the energetic coupling between chemical reactions, deformable interfaces, and hydrodynamics, establishing a framework for nonequilibrium transport and pattern formation in chemically active emulsions. Our work may help explain how reactions reshape biomolecular condensates and protocells~\cite{zwicker2017,hyman2014,berry2018,li2026morphogenesis}, and further suggests that switching between two cell states---analogous to the reversible $A\rightleftharpoons B$ conversion---could drive collective flows during tissue morphogenesis~\cite{ranft2010,heisenberg2013,alert2020migration}.

\noindent
{\it \bf Acknowledgments.}---
J.Y. acknowledges support from the National Natural Science Foundation of China (Grant No. 22503076) and the Guangdong Provincial Talent Program (Grant No. 2024GA11X007). D.Z. acknowledges funding from the Max Planck Society and the European Union (ERC,
EmulSim, No. 101044662).

\raggedbottom
\medskip
\centerline{\bf End Matter}

\inlineapp{Comparison with passive-emulsion flow}\label{app:passive_comparison}%
Passive emulsions ($R=0$) at weak inertia ($\mathrm{Sc}=100$) exhibit smooth, laminar-like flow structures [Fig.~\ref{fig:passive_comparison}(a)] instead of spatially disordered vortical structures observed in active emulsions [Fig.~\ref{fig:velocity_memory}(a)--(c)].
Concomitantly, spatiotemporal evolution is slow as coarsening proceeds [Fig.~\ref{fig:passive_comparison}(b)], in contrast to the persistent spatiotemporal disorder in active emulsions [Fig.~\ref{fig:velocity_memory}(d)--(f)].
These contrasts confirm that chemical reactions are essential for sustaining turbulent dynamics even at weak inertia.

\begin{figure}[tb]
    \centering
    \includegraphics[width=.9\columnwidth]{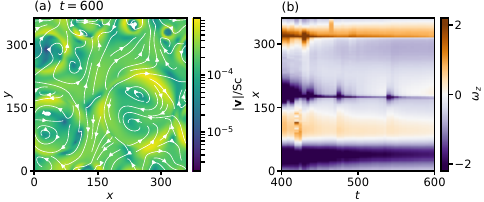}
    \caption{\textbf{Passive emulsions exhibit smooth, slowly evolving flows rather than sustained turbulence.}
    Flow organization in a passive emulsion at $R=0$ and $\mathrm{Sc}=100$.
    (a) Central-plane flow field, where white streamlines indicate the in-plane velocity and the logarithmic color scale denotes the normalized three-component speed $|\bm v|/\mathrm{Sc}$.
    (b) Space--time diagram of the signed vorticity $\omega_z$ in units of its root-mean-square value along the fixed central line $y=L_y/2$, $z=L_z/2$; persistent bands reflect slowly evolving spatial organization.}
    \label{fig:passive_comparison}
\end{figure}

\inlineapp{Global energy budgets}\label{app:global_budget}%
The global energy budgets depend on the strength of inertia quantified by $\mathrm{Sc}$.
While the dimensionless budgets depend only weakly on $\mathrm{Sc}$ [Fig.~\ref{fig:combined_budget}(a)], the dimensional quantities strongly increase when inertia matters more for smaller $\mathrm{Sc}$ [Fig.~\ref{fig:combined_budget}(b)].
In both cases, most of the chemical power input is balanced by diffusive dissipation, whereas capillary energy transfer to the flow and viscous dissipation are comparatively small. Thus, the pronounced inertial reorganization of the spectral energy pathways discussed in the main text occurs despite relatively weak changes in their global budgets.

\begin{figure}[tb]
    \centering
    \includegraphics[width=.9\columnwidth]{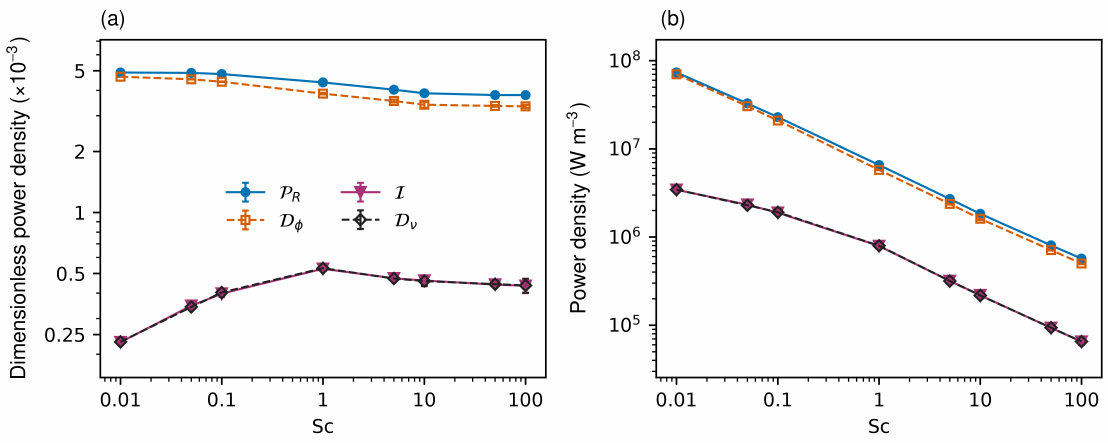}
    \caption{\textbf{Diffusive dissipation dominates the energy budget across inertial regimes.}
    (a) Dimensionless chemical power input $\mathcal P_R$, diffusive dissipation $\mathcal D_\phi\ge 0$, net capillary energy transfer to the flow $\mathcal{I}$, and viscous dissipation $\mathcal D_\nu\ge 0$ as a function of $\mathrm{Sc}$. Dissipation rates are shown as positive quantities to facilitate comparison. 
    (b) Corresponding dimensional energy budgets mapped using interface width $w=10^{-7}\,\mathrm{m}$, interfacial tension $\gamma=10^{-3}\,\mathrm{N/m}$, and diffusivity $D=10^{-9}\mathrm{Sc}^{-1/2}\,\mathrm{m^2/s}$~\cite{datt2026}.
    }
    \label{fig:combined_budget}
\end{figure}


\inlineapp{Spatial organization of dissipation channels}\label{app:dissipation}%
Globally, energy is dissipated via viscosity and diffusion [Eqs.~\eqref{eq:dissipation}].
Locally, diffusive dissipation dominates at droplet interfaces [compare Fig.~\ref{fig:flow_slices}(c) and (a)], whereas viscous dissipation takes place everywhere [Fig.~\ref{fig:flow_slices}(b)], which is also quantified by the Pearson correlation [Fig.~\ref{fig:flow_slices}(d)].
This spatial separation between the two dissipation channels remains robust across all inertial regimes despite inertia-induced reorganization of droplet morphology and flow structures.

\begin{figure}[tb]
    \centering
    \includegraphics[width=\columnwidth]{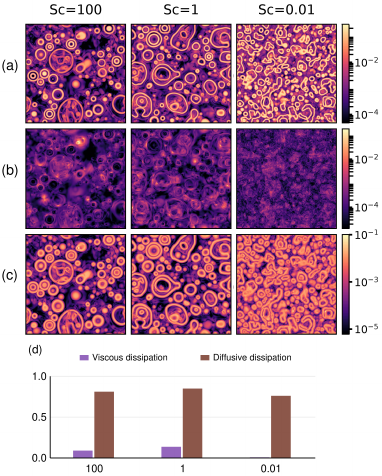}
    \caption{\textbf{Diffusive dissipation localizes to interfaces, whereas viscous dissipation takes place everywhere.}
    Central-plane slices showing (a) interface intensity $|\nabla\phi|^2$, (b) viscous dissipation $\frac{2}{H} S_{ij}S_{ij}$, and (c) diffusive dissipation $|\nabla\mu|^2$, with columns corresponding to $\mathrm{Sc}=100$, $1$, and $0.01$.
    (d) Zero-lag Pearson image correlation between the interface intensity (panel a) and the dissipation fields (panels b and c) for the three values of $\mathrm{Sc}$.}
    \label{fig:flow_slices}
\end{figure}


\begin{thebibliography}{52}%
\makeatletter
\providecommand \@ifxundefined [1]{%
 \@ifx{#1\undefined}
}%
\providecommand \@ifnum [1]{%
 \ifnum #1\expandafter \@firstoftwo
 \else \expandafter \@secondoftwo
 \fi
}%
\providecommand \@ifx [1]{%
 \ifx #1\expandafter \@firstoftwo
 \else \expandafter \@secondoftwo
 \fi
}%
\providecommand \natexlab [1]{#1}%
\providecommand \enquote  [1]{``#1''}%
\providecommand \bibnamefont  [1]{#1}%
\providecommand \bibfnamefont [1]{#1}%
\providecommand \citenamefont [1]{#1}%
\providecommand \href@noop [0]{\@secondoftwo}%
\providecommand \href [0]{\begingroup \@sanitize@url \@href}%
\providecommand \@href[1]{\@@startlink{#1}\@@href}%
\providecommand \@@href[1]{\endgroup#1\@@endlink}%
\providecommand \@sanitize@url [0]{\catcode `\\12\catcode `\$12\catcode
  `\&12\catcode `\#12\catcode `\^12\catcode `\_12\catcode `\%12\relax}%
\providecommand \@@startlink[1]{}%
\providecommand \@@endlink[0]{}%
\providecommand \url  [0]{\begingroup\@sanitize@url \@url }%
\providecommand \@url [1]{\endgroup\@href {#1}{\urlprefix }}%
\providecommand \urlprefix  [0]{URL }%
\providecommand \Eprint [0]{\href }%
\providecommand \doibase [0]{http://dx.doi.org/}%
\providecommand \selectlanguage [0]{\@gobble}%
\providecommand \bibinfo  [0]{\@secondoftwo}%
\providecommand \bibfield  [0]{\@secondoftwo}%
\providecommand \translation [1]{[#1]}%
\providecommand \BibitemOpen [0]{}%
\providecommand \bibitemStop [0]{}%
\providecommand \bibitemNoStop [0]{.\EOS\space}%
\providecommand \EOS [0]{\spacefactor3000\relax}%
\providecommand \BibitemShut  [1]{\csname bibitem#1\endcsname}%
\let\auto@bib@innerbib\@empty
\bibitem [{\citenamefont {Cates}\ and\ \citenamefont
  {Tjhung}(2018)}]{cates2018}%
  \BibitemOpen
  \bibfield  {author} {\bibinfo {author} {\bibfnamefont {M.~E.}\ \bibnamefont
  {Cates}}\ and\ \bibinfo {author} {\bibfnamefont {E.}~\bibnamefont {Tjhung}},\
  }\bibfield  {title} {\enquote {\bibinfo {title} {{Theories of binary fluid
  mixtures: From phase-separation kinetics to active emulsions}},}\ }\href
  {\doibase 10.1017/jfm.2017.832} {\bibfield  {journal} {\bibinfo  {journal}
  {J. Fluid Mech.}\ }\textbf {\bibinfo {volume} {836}},\ \bibinfo {pages} {P1}
  (\bibinfo {year} {2018})}\BibitemShut {NoStop}%
\bibitem [{\citenamefont {Weber}\ \emph {et~al.}(2019)\citenamefont {Weber},
  \citenamefont {Zwicker}, \citenamefont {J\"ulicher},\ and\ \citenamefont
  {Lee}}]{weber2019}%
  \BibitemOpen
  \bibfield  {author} {\bibinfo {author} {\bibfnamefont {C.~A.}\ \bibnamefont
  {Weber}}, \bibinfo {author} {\bibfnamefont {D.}~\bibnamefont {Zwicker}},
  \bibinfo {author} {\bibfnamefont {F.}~\bibnamefont {J\"ulicher}}, \ and\
  \bibinfo {author} {\bibfnamefont {C.~F.}\ \bibnamefont {Lee}},\ }\bibfield
  {title} {\enquote {\bibinfo {title} {{Physics of active emulsions}},}\ }\href
  {\doibase 10.1088/1361-6633/ab052b} {\bibfield  {journal} {\bibinfo
  {journal} {Rep. Prog. Phys.}\ }\textbf {\bibinfo {volume} {82}},\ \bibinfo
  {pages} {064601} (\bibinfo {year} {2019})}\BibitemShut {NoStop}%
\bibitem [{\citenamefont {Zwicker}(2022)}]{zwicker2022}%
  \BibitemOpen
  \bibfield  {author} {\bibinfo {author} {\bibfnamefont {D.}~\bibnamefont
  {Zwicker}},\ }\bibfield  {title} {\enquote {\bibinfo {title} {{The
  intertwined physics of active chemical reactions and phase separation}},}\
  }\href {\doibase 10.1016/j.cocis.2022.101606} {\bibfield  {journal} {\bibinfo
   {journal} {Curr. Opin. Colloid Interface Sci.}\ }\textbf {\bibinfo {volume}
  {61}},\ \bibinfo {pages} {101606} (\bibinfo {year} {2022})}\BibitemShut
  {NoStop}%
\bibitem [{\citenamefont {Glotzer}\ \emph {et~al.}(1994)\citenamefont
  {Glotzer}, \citenamefont {Stauffer},\ and\ \citenamefont
  {Jan}}]{glotzer1994}%
  \BibitemOpen
  \bibfield  {author} {\bibinfo {author} {\bibfnamefont {S.~C.}\ \bibnamefont
  {Glotzer}}, \bibinfo {author} {\bibfnamefont {D.}~\bibnamefont {Stauffer}}, \
  and\ \bibinfo {author} {\bibfnamefont {N.}~\bibnamefont {Jan}},\ }\bibfield
  {title} {\enquote {\bibinfo {title} {{Monte Carlo simulations of phase
  separation in chemically reactive binary mixtures}},}\ }\href {\doibase
  10.1103/PhysRevLett.72.4109} {\bibfield  {journal} {\bibinfo  {journal}
  {Phys. Rev. Lett.}\ }\textbf {\bibinfo {volume} {72}},\ \bibinfo {pages}
  {4109} (\bibinfo {year} {1994})}\BibitemShut {NoStop}%
\bibitem [{\citenamefont {Zwicker}\ \emph {et~al.}(2015)\citenamefont
  {Zwicker}, \citenamefont {Hyman},\ and\ \citenamefont
  {J\"ulicher}}]{zwicker2015}%
  \BibitemOpen
  \bibfield  {author} {\bibinfo {author} {\bibfnamefont {D.}~\bibnamefont
  {Zwicker}}, \bibinfo {author} {\bibfnamefont {A.~A.}\ \bibnamefont {Hyman}},
  \ and\ \bibinfo {author} {\bibfnamefont {F.}~\bibnamefont {J\"ulicher}},\
  }\bibfield  {title} {\enquote {\bibinfo {title} {{Suppression of Ostwald
  ripening in active emulsions}},}\ }\href {\doibase
  10.1103/PhysRevE.92.012317} {\bibfield  {journal} {\bibinfo  {journal} {Phys.
  Rev. E}\ }\textbf {\bibinfo {volume} {92}},\ \bibinfo {pages} {012317}
  (\bibinfo {year} {2015})}\BibitemShut {NoStop}%
\bibitem [{\citenamefont {Onuki}(2002)}]{onuki2002phase}%
  \BibitemOpen
  \bibfield  {author} {\bibinfo {author} {\bibfnamefont {Akira}\ \bibnamefont
  {Onuki}},\ }\href@noop {} {\emph {\bibinfo {title} {Phase transition
  dynamics}}}\ (\bibinfo  {publisher} {Cambridge University Press},\ \bibinfo
  {year} {2002})\BibitemShut {NoStop}%
\bibitem [{\citenamefont {Lu}\ and\ \citenamefont
  {Zhao}(2026)}]{lu2026macromolecular}%
  \BibitemOpen
  \bibfield  {author} {\bibinfo {author} {\bibfnamefont {Zhongyuan}\
  \bibnamefont {Lu}}\ and\ \bibinfo {author} {\bibfnamefont {Li}~\bibnamefont
  {Zhao}},\ }\bibfield  {title} {\enquote {\bibinfo {title} {Condensed matter
  chemistry in macromolecular phase separation and self-assembly},}\ }in\ \href
  {\doibase 10.1016/B978-0-443-44921-5.00007-9} {\emph {\bibinfo {booktitle}
  {Condensed Matter Structural Chemistry}}}\ (\bibinfo  {publisher}
  {Elsevier},\ \bibinfo {year} {2026})\ Chap.~\bibinfo {chapter} {6}, pp.\
  \bibinfo {pages} {199--229}\BibitemShut {NoStop}%
\bibitem [{\citenamefont {Zwicker}\ \emph {et~al.}(2017)\citenamefont
  {Zwicker}, \citenamefont {Seyboldt}, \citenamefont {Weber}, \citenamefont
  {Hyman},\ and\ \citenamefont {J\"ulicher}}]{zwicker2017}%
  \BibitemOpen
  \bibfield  {author} {\bibinfo {author} {\bibfnamefont {D.}~\bibnamefont
  {Zwicker}}, \bibinfo {author} {\bibfnamefont {R.}~\bibnamefont {Seyboldt}},
  \bibinfo {author} {\bibfnamefont {C.~A.}\ \bibnamefont {Weber}}, \bibinfo
  {author} {\bibfnamefont {A.~A.}\ \bibnamefont {Hyman}}, \ and\ \bibinfo
  {author} {\bibfnamefont {F.}~\bibnamefont {J\"ulicher}},\ }\bibfield  {title}
  {\enquote {\bibinfo {title} {{Growth and division of active droplets provides
  a model for protocells}},}\ }\href {\doibase 10.1038/nphys3984} {\bibfield
  {journal} {\bibinfo  {journal} {Nat. Phys.}\ }\textbf {\bibinfo {volume}
  {13}},\ \bibinfo {pages} {408} (\bibinfo {year} {2017})}\BibitemShut
  {NoStop}%
\bibitem [{\citenamefont {Bauermann}\ \emph {et~al.}(2023)\citenamefont
  {Bauermann}, \citenamefont {Bartolucci}, \citenamefont {Boekhoven},
  \citenamefont {Weber},\ and\ \citenamefont {J\"ulicher}}]{bauermann2023}%
  \BibitemOpen
  \bibfield  {author} {\bibinfo {author} {\bibfnamefont {J.}~\bibnamefont
  {Bauermann}}, \bibinfo {author} {\bibfnamefont {G.}~\bibnamefont
  {Bartolucci}}, \bibinfo {author} {\bibfnamefont {J.}~\bibnamefont
  {Boekhoven}}, \bibinfo {author} {\bibfnamefont {C.~A.}\ \bibnamefont
  {Weber}}, \ and\ \bibinfo {author} {\bibfnamefont {F.}~\bibnamefont
  {J\"ulicher}},\ }\bibfield  {title} {\enquote {\bibinfo {title} {{Formation
  of liquid shells in active droplet systems}},}\ }\href {\doibase
  10.1103/PhysRevResearch.5.043246} {\bibfield  {journal} {\bibinfo  {journal}
  {Phys. Rev. Research}\ }\textbf {\bibinfo {volume} {5}},\ \bibinfo {pages}
  {043246} (\bibinfo {year} {2023})}\BibitemShut {NoStop}%
\bibitem [{\citenamefont {Seyboldt}\ and\ \citenamefont
  {J\"ulicher}(2018)}]{seyboldt2018}%
  \BibitemOpen
  \bibfield  {author} {\bibinfo {author} {\bibfnamefont {R.}~\bibnamefont
  {Seyboldt}}\ and\ \bibinfo {author} {\bibfnamefont {F.}~\bibnamefont
  {J\"ulicher}},\ }\bibfield  {title} {\enquote {\bibinfo {title} {{Role of
  hydrodynamic flows in chemically driven droplet division}},}\ }\href
  {https://arxiv.org/abs/1803.03425} {\bibfield  {journal} {\bibinfo  {journal}
  {New J. Phys.}\ }\textbf {\bibinfo {volume} {20}},\ \bibinfo {pages} {105010}
  (\bibinfo {year} {2018})}\BibitemShut {NoStop}%
\bibitem [{\citenamefont {Hyman}\ \emph {et~al.}(2014)\citenamefont {Hyman},
  \citenamefont {Weber},\ and\ \citenamefont {J\"ulicher}}]{hyman2014}%
  \BibitemOpen
  \bibfield  {author} {\bibinfo {author} {\bibfnamefont {A.~A.}\ \bibnamefont
  {Hyman}}, \bibinfo {author} {\bibfnamefont {C.~A.}\ \bibnamefont {Weber}}, \
  and\ \bibinfo {author} {\bibfnamefont {F.}~\bibnamefont {J\"ulicher}},\
  }\bibfield  {title} {\enquote {\bibinfo {title} {{Liquid-liquid phase
  separation in biology}},}\ }\href {\doibase
  10.1146/annurev-cellbio-100913-013325} {\bibfield  {journal} {\bibinfo
  {journal} {Annu. Rev. Cell Dev. Biol.}\ }\textbf {\bibinfo {volume} {30}},\
  \bibinfo {pages} {39} (\bibinfo {year} {2014})}\BibitemShut {NoStop}%
\bibitem [{\citenamefont {Berry}\ \emph {et~al.}(2018)\citenamefont {Berry},
  \citenamefont {Brangwynne},\ and\ \citenamefont {Haataja}}]{berry2018}%
  \BibitemOpen
  \bibfield  {author} {\bibinfo {author} {\bibfnamefont {J.}~\bibnamefont
  {Berry}}, \bibinfo {author} {\bibfnamefont {C.~P.}\ \bibnamefont
  {Brangwynne}}, \ and\ \bibinfo {author} {\bibfnamefont {M.}~\bibnamefont
  {Haataja}},\ }\bibfield  {title} {\enquote {\bibinfo {title} {{Physical
  principles of intracellular organization via active and passive phase
  transitions}},}\ }\href {\doibase 10.1088/1361-6633/aaa61e} {\bibfield
  {journal} {\bibinfo  {journal} {Rep. Prog. Phys.}\ }\textbf {\bibinfo
  {volume} {81}},\ \bibinfo {pages} {046601} (\bibinfo {year}
  {2018})}\BibitemShut {NoStop}%
\bibitem [{\citenamefont {Bauermann}\ \emph {et~al.}(2022)\citenamefont
  {Bauermann}, \citenamefont {Laha}, \citenamefont {McCall}, \citenamefont
  {J\"ulicher},\ and\ \citenamefont {Weber}}]{bauermann2022}%
  \BibitemOpen
  \bibfield  {author} {\bibinfo {author} {\bibfnamefont {J.}~\bibnamefont
  {Bauermann}}, \bibinfo {author} {\bibfnamefont {S.}~\bibnamefont {Laha}},
  \bibinfo {author} {\bibfnamefont {P.~M.}\ \bibnamefont {McCall}}, \bibinfo
  {author} {\bibfnamefont {F.}~\bibnamefont {J\"ulicher}}, \ and\ \bibinfo
  {author} {\bibfnamefont {C.~A.}\ \bibnamefont {Weber}},\ }\bibfield  {title}
  {\enquote {\bibinfo {title} {{Chemical kinetics and mass action in coexisting
  phases}},}\ }\href {\doibase 10.1021/jacs.2c06265} {\bibfield  {journal}
  {\bibinfo  {journal} {J. Am. Chem. Soc.}\ }\textbf {\bibinfo {volume}
  {144}},\ \bibinfo {pages} {19294} (\bibinfo {year} {2022})}\BibitemShut
  {NoStop}%
\bibitem [{\citenamefont {Hohenberg}\ and\ \citenamefont
  {Halperin}(1977)}]{hohenberg1977}%
  \BibitemOpen
  \bibfield  {author} {\bibinfo {author} {\bibfnamefont {P.~C.}\ \bibnamefont
  {Hohenberg}}\ and\ \bibinfo {author} {\bibfnamefont {B.~I.}\ \bibnamefont
  {Halperin}},\ }\bibfield  {title} {\enquote {\bibinfo {title} {{Theory of
  dynamic critical phenomena}},}\ }\href {\doibase 10.1103/RevModPhys.49.435}
  {\bibfield  {journal} {\bibinfo  {journal} {Rev. Mod. Phys.}\ }\textbf
  {\bibinfo {volume} {49}},\ \bibinfo {pages} {435} (\bibinfo {year}
  {1977})}\BibitemShut {NoStop}%
\bibitem [{\citenamefont {Siggia}(1979)}]{siggia1979}%
  \BibitemOpen
  \bibfield  {author} {\bibinfo {author} {\bibfnamefont {E.~D.}\ \bibnamefont
  {Siggia}},\ }\bibfield  {title} {\enquote {\bibinfo {title} {{Late stages of
  spinodal decomposition in a binary mixture}},}\ }\href {\doibase
  10.1103/PhysRevA.20.595} {\bibfield  {journal} {\bibinfo  {journal} {Phys.
  Rev. A}\ }\textbf {\bibinfo {volume} {20}},\ \bibinfo {pages} {595} (\bibinfo
  {year} {1979})}\BibitemShut {NoStop}%
\bibitem [{\citenamefont {Bray}(2002)}]{bray2002}%
  \BibitemOpen
  \bibfield  {author} {\bibinfo {author} {\bibfnamefont {A.~J.}\ \bibnamefont
  {Bray}},\ }\bibfield  {title} {\enquote {\bibinfo {title} {{Theory of
  phase-ordering kinetics}},}\ }\href {\doibase 10.1080/00018730110117433}
  {\bibfield  {journal} {\bibinfo  {journal} {Adv. Phys.}\ }\textbf {\bibinfo
  {volume} {51}},\ \bibinfo {pages} {481} (\bibinfo {year} {2002})}\BibitemShut
  {NoStop}%
\bibitem [{\citenamefont {Miguel}\ \emph {et~al.}(1985)\citenamefont {Miguel},
  \citenamefont {Grant},\ and\ \citenamefont {Gunton}}]{sanmiguel1985}%
  \BibitemOpen
  \bibfield  {author} {\bibinfo {author} {\bibfnamefont {M.~San}\ \bibnamefont
  {Miguel}}, \bibinfo {author} {\bibfnamefont {M.}~\bibnamefont {Grant}}, \
  and\ \bibinfo {author} {\bibfnamefont {J.~D.}\ \bibnamefont {Gunton}},\
  }\bibfield  {title} {\enquote {\bibinfo {title} {{Phase separation in
  two-dimensional binary fluids}},}\ }\href {\doibase 10.1103/PhysRevA.31.1001}
  {\bibfield  {journal} {\bibinfo  {journal} {Phys. Rev. A}\ }\textbf {\bibinfo
  {volume} {31}},\ \bibinfo {pages} {1001} (\bibinfo {year}
  {1985})}\BibitemShut {NoStop}%
\bibitem [{\citenamefont {Kendon}\ \emph {et~al.}(2001)\citenamefont {Kendon},
  \citenamefont {Cates}, \citenamefont {Pagonabarraga}, \citenamefont
  {Desplat},\ and\ \citenamefont {Bladon}}]{kendon2001}%
  \BibitemOpen
  \bibfield  {author} {\bibinfo {author} {\bibfnamefont {V.~M.}\ \bibnamefont
  {Kendon}}, \bibinfo {author} {\bibfnamefont {M.~E.}\ \bibnamefont {Cates}},
  \bibinfo {author} {\bibfnamefont {I.}~\bibnamefont {Pagonabarraga}}, \bibinfo
  {author} {\bibfnamefont {J.-C.}\ \bibnamefont {Desplat}}, \ and\ \bibinfo
  {author} {\bibfnamefont {P.}~\bibnamefont {Bladon}},\ }\bibfield  {title}
  {\enquote {\bibinfo {title} {{Inertial effects in three-dimensional spinodal
  decomposition of a symmetric binary fluid mixture: A lattice Boltzmann
  study}},}\ }\href {\doibase 10.1017/S0022112001004682} {\bibfield  {journal}
  {\bibinfo  {journal} {J. Fluid Mech.}\ }\textbf {\bibinfo {volume} {440}},\
  \bibinfo {pages} {147} (\bibinfo {year} {2001})}\BibitemShut {NoStop}%
\bibitem [{\citenamefont {Lowengrub}\ and\ \citenamefont
  {Truskinovsky}(1998)}]{lowengrub1998}%
  \BibitemOpen
  \bibfield  {author} {\bibinfo {author} {\bibfnamefont {J.}~\bibnamefont
  {Lowengrub}}\ and\ \bibinfo {author} {\bibfnamefont {L.}~\bibnamefont
  {Truskinovsky}},\ }\bibfield  {title} {\enquote {\bibinfo {title}
  {{Quasi-incompressible Cahn--Hilliard fluids and topological transitions}},}\
  }\href {\doibase 10.1098/rspa.1998.0273} {\bibfield  {journal} {\bibinfo
  {journal} {Proc. R. Soc. A}\ }\textbf {\bibinfo {volume} {454}},\ \bibinfo
  {pages} {2617} (\bibinfo {year} {1998})}\BibitemShut {NoStop}%
\bibitem [{\citenamefont {Yuan}\ \emph {et~al.}(2023)\citenamefont {Yuan},
  \citenamefont {Tateno},\ and\ \citenamefont {Tanaka}}]{Yuan2023Mechanical}%
  \BibitemOpen
  \bibfield  {author} {\bibinfo {author} {\bibfnamefont {Jiaxing}\ \bibnamefont
  {Yuan}}, \bibinfo {author} {\bibfnamefont {Michio}\ \bibnamefont {Tateno}}, \
  and\ \bibinfo {author} {\bibfnamefont {Hajime}\ \bibnamefont {Tanaka}},\
  }\bibfield  {title} {\enquote {\bibinfo {title} {Mechanical slowing down of
  network-forming phase separation of polymer solutions},}\ }\href {\doibase
  https://doi.org/10.1021/acsnano.3c04657} {\bibfield  {journal} {\bibinfo
  {journal} {ACS Nano}\ }\textbf {\bibinfo {volume} {17}},\ \bibinfo {pages}
  {18025--18036} (\bibinfo {year} {2023})}\BibitemShut {NoStop}%
\bibitem [{\citenamefont {Tateno}\ \emph {et~al.}(2025)\citenamefont {Tateno},
  \citenamefont {Yuan},\ and\ \citenamefont {Tanaka}}]{tateno2025impact}%
  \BibitemOpen
  \bibfield  {author} {\bibinfo {author} {\bibfnamefont {Michio}\ \bibnamefont
  {Tateno}}, \bibinfo {author} {\bibfnamefont {Jiaxing}\ \bibnamefont {Yuan}},
  \ and\ \bibinfo {author} {\bibfnamefont {Hajime}\ \bibnamefont {Tanaka}},\
  }\bibfield  {title} {\enquote {\bibinfo {title} {The impact of
  colloid-solvent dynamic coupling on the coarsening rate of colloidal phase
  separation},}\ }\href {\doibase 10.1016/j.jcis.2025.01.004} {\bibfield
  {journal} {\bibinfo  {journal} {J. Colloid Interface Sci.}\ }\textbf
  {\bibinfo {volume} {684}},\ \bibinfo {pages} {21--28} (\bibinfo {year}
  {2025})}\BibitemShut {NoStop}%
\bibitem [{\citenamefont {Huo}\ \emph {et~al.}(2003)\citenamefont {Huo},
  \citenamefont {Jiang}, \citenamefont {Zhang},\ and\ \citenamefont
  {Yang}}]{huo2003}%
  \BibitemOpen
  \bibfield  {author} {\bibinfo {author} {\bibfnamefont {Y.}~\bibnamefont
  {Huo}}, \bibinfo {author} {\bibfnamefont {X.}~\bibnamefont {Jiang}}, \bibinfo
  {author} {\bibfnamefont {H.}~\bibnamefont {Zhang}}, \ and\ \bibinfo {author}
  {\bibfnamefont {Y.}~\bibnamefont {Yang}},\ }\bibfield  {title} {\enquote
  {\bibinfo {title} {{Hydrodynamic effects on phase separation of binary
  mixtures with reversible chemical reaction}},}\ }\href {\doibase
  10.1063/1.1571511} {\bibfield  {journal} {\bibinfo  {journal} {J. Chem.
  Phys.}\ }\textbf {\bibinfo {volume} {118}},\ \bibinfo {pages} {9830}
  (\bibinfo {year} {2003})}\BibitemShut {NoStop}%
\bibitem [{\citenamefont {Huo}\ \emph {et~al.}(2004)\citenamefont {Huo},
  \citenamefont {Zhang},\ and\ \citenamefont {Yang}}]{huo2004}%
  \BibitemOpen
  \bibfield  {author} {\bibinfo {author} {\bibfnamefont {Y.}~\bibnamefont
  {Huo}}, \bibinfo {author} {\bibfnamefont {H.}~\bibnamefont {Zhang}}, \ and\
  \bibinfo {author} {\bibfnamefont {Y.}~\bibnamefont {Yang}},\ }\bibfield
  {title} {\enquote {\bibinfo {title} {{Effects of reversible chemical reaction
  on morphology and domain growth of phase separating binary mixtures with
  viscosity difference}},}\ }\href {\doibase 10.1002/mats.200300021} {\bibfield
   {journal} {\bibinfo  {journal} {Macromol. Theory Simul.}\ }\textbf {\bibinfo
  {volume} {13}},\ \bibinfo {pages} {280} (\bibinfo {year} {2004})}\BibitemShut
  {NoStop}%
\bibitem [{\citenamefont {Datt}\ \emph {et~al.}(2026)\citenamefont {Datt},
  \citenamefont {Bauermann}, \citenamefont {Budanur},\ and\ \citenamefont
  {J\"ulicher}}]{datt2026}%
  \BibitemOpen
  \bibfield  {author} {\bibinfo {author} {\bibfnamefont {C.}~\bibnamefont
  {Datt}}, \bibinfo {author} {\bibfnamefont {J.}~\bibnamefont {Bauermann}},
  \bibinfo {author} {\bibfnamefont {N.~B.}\ \bibnamefont {Budanur}}, \ and\
  \bibinfo {author} {\bibfnamefont {F.}~\bibnamefont {J\"ulicher}},\ }\bibfield
   {title} {\enquote {\bibinfo {title} {{Fluid flow and spatiotemporal chaos in
  chemically active emulsions}},}\ }\href {\doibase 10.1103/z1hs-ydjc}
  {\bibfield  {journal} {\bibinfo  {journal} {Phys. Rev. Lett.}\ }\textbf
  {\bibinfo {volume} {136}},\ \bibinfo {pages} {254001} (\bibinfo {year}
  {2026})}\BibitemShut {NoStop}%
\bibitem [{\citenamefont {Marchetti}\ \emph {et~al.}(2013)\citenamefont
  {Marchetti}, \citenamefont {Joanny}, \citenamefont {Ramaswamy}, \citenamefont
  {Liverpool}, \citenamefont {Prost}, \citenamefont {Rao},\ and\ \citenamefont
  {Simha}}]{marchetti2013}%
  \BibitemOpen
  \bibfield  {author} {\bibinfo {author} {\bibfnamefont {M.~C.}\ \bibnamefont
  {Marchetti}}, \bibinfo {author} {\bibfnamefont {J.-F.}\ \bibnamefont
  {Joanny}}, \bibinfo {author} {\bibfnamefont {S.}~\bibnamefont {Ramaswamy}},
  \bibinfo {author} {\bibfnamefont {T.~B.}\ \bibnamefont {Liverpool}}, \bibinfo
  {author} {\bibfnamefont {J.}~\bibnamefont {Prost}}, \bibinfo {author}
  {\bibfnamefont {M.}~\bibnamefont {Rao}}, \ and\ \bibinfo {author}
  {\bibfnamefont {R.~A.}\ \bibnamefont {Simha}},\ }\bibfield  {title} {\enquote
  {\bibinfo {title} {{Hydrodynamics of soft active matter}},}\ }\href {\doibase
  10.1103/RevModPhys.85.1143} {\bibfield  {journal} {\bibinfo  {journal} {Rev.
  Mod. Phys.}\ }\textbf {\bibinfo {volume} {85}},\ \bibinfo {pages} {1143}
  (\bibinfo {year} {2013})}\BibitemShut {NoStop}%
\bibitem [{\citenamefont {Wensink}\ \emph {et~al.}(2012)\citenamefont
  {Wensink}, \citenamefont {Dunkel}, \citenamefont {Heidenreich}, \citenamefont
  {Drescher}, \citenamefont {Goldstein}, \citenamefont {L\"owen},\ and\
  \citenamefont {Yeomans}}]{wensink2012}%
  \BibitemOpen
  \bibfield  {author} {\bibinfo {author} {\bibfnamefont {H.~H.}\ \bibnamefont
  {Wensink}}, \bibinfo {author} {\bibfnamefont {J.}~\bibnamefont {Dunkel}},
  \bibinfo {author} {\bibfnamefont {S.}~\bibnamefont {Heidenreich}}, \bibinfo
  {author} {\bibfnamefont {K.}~\bibnamefont {Drescher}}, \bibinfo {author}
  {\bibfnamefont {R.~E.}\ \bibnamefont {Goldstein}}, \bibinfo {author}
  {\bibfnamefont {H.}~\bibnamefont {L\"owen}}, \ and\ \bibinfo {author}
  {\bibfnamefont {J.~M.}\ \bibnamefont {Yeomans}},\ }\bibfield  {title}
  {\enquote {\bibinfo {title} {{Meso-scale turbulence in living fluids}},}\
  }\href {\doibase 10.1073/pnas.1202032109} {\bibfield  {journal} {\bibinfo
  {journal} {Proc. Natl. Acad. Sci. U.S.A.}\ }\textbf {\bibinfo {volume}
  {109}},\ \bibinfo {pages} {14308} (\bibinfo {year} {2012})}\BibitemShut
  {NoStop}%
\bibitem [{\citenamefont {Dunkel}\ \emph {et~al.}(2013)\citenamefont {Dunkel},
  \citenamefont {Heidenreich}, \citenamefont {Drescher}, \citenamefont
  {Wensink}, \citenamefont {B\"ar},\ and\ \citenamefont
  {Goldstein}}]{dunkel2013}%
  \BibitemOpen
  \bibfield  {author} {\bibinfo {author} {\bibfnamefont {J.}~\bibnamefont
  {Dunkel}}, \bibinfo {author} {\bibfnamefont {S.}~\bibnamefont {Heidenreich}},
  \bibinfo {author} {\bibfnamefont {K.}~\bibnamefont {Drescher}}, \bibinfo
  {author} {\bibfnamefont {H.~H.}\ \bibnamefont {Wensink}}, \bibinfo {author}
  {\bibfnamefont {M.}~\bibnamefont {B\"ar}}, \ and\ \bibinfo {author}
  {\bibfnamefont {R.~E.}\ \bibnamefont {Goldstein}},\ }\bibfield  {title}
  {\enquote {\bibinfo {title} {{Fluid dynamics of bacterial turbulence}},}\
  }\href {\doibase 10.1103/PhysRevLett.110.228102} {\bibfield  {journal}
  {\bibinfo  {journal} {Phys. Rev. Lett.}\ }\textbf {\bibinfo {volume} {110}},\
  \bibinfo {pages} {228102} (\bibinfo {year} {2013})}\BibitemShut {NoStop}%
\bibitem [{\citenamefont {Sanchez}\ \emph {et~al.}(2012)\citenamefont
  {Sanchez}, \citenamefont {Chen}, \citenamefont {DeCamp}, \citenamefont
  {Heymann},\ and\ \citenamefont {Dogic}}]{sanchez2012}%
  \BibitemOpen
  \bibfield  {author} {\bibinfo {author} {\bibfnamefont {T.}~\bibnamefont
  {Sanchez}}, \bibinfo {author} {\bibfnamefont {D.~T.~N.}\ \bibnamefont
  {Chen}}, \bibinfo {author} {\bibfnamefont {S.~J.}\ \bibnamefont {DeCamp}},
  \bibinfo {author} {\bibfnamefont {M.}~\bibnamefont {Heymann}}, \ and\
  \bibinfo {author} {\bibfnamefont {Z.}~\bibnamefont {Dogic}},\ }\bibfield
  {title} {\enquote {\bibinfo {title} {{Spontaneous motion in hierarchically
  assembled active matter}},}\ }\href {\doibase 10.1038/nature11591} {\bibfield
   {journal} {\bibinfo  {journal} {Nature}\ }\textbf {\bibinfo {volume}
  {491}},\ \bibinfo {pages} {431} (\bibinfo {year} {2012})}\BibitemShut
  {NoStop}%
\bibitem [{\citenamefont {Giomi}(2015)}]{giomi2015}%
  \BibitemOpen
  \bibfield  {author} {\bibinfo {author} {\bibfnamefont {L.}~\bibnamefont
  {Giomi}},\ }\bibfield  {title} {\enquote {\bibinfo {title} {{Geometry and
  topology of turbulence in active nematics}},}\ }\href {\doibase
  10.1103/PhysRevX.5.031003} {\bibfield  {journal} {\bibinfo  {journal} {Phys.
  Rev. X}\ }\textbf {\bibinfo {volume} {5}},\ \bibinfo {pages} {031003}
  (\bibinfo {year} {2015})}\BibitemShut {NoStop}%
\bibitem [{\citenamefont {Alert}\ \emph {et~al.}(2020)\citenamefont {Alert},
  \citenamefont {Joanny},\ and\ \citenamefont {Casademunt}}]{alert2020}%
  \BibitemOpen
  \bibfield  {author} {\bibinfo {author} {\bibfnamefont {R.}~\bibnamefont
  {Alert}}, \bibinfo {author} {\bibfnamefont {J.-F.}\ \bibnamefont {Joanny}}, \
  and\ \bibinfo {author} {\bibfnamefont {J.}~\bibnamefont {Casademunt}},\
  }\bibfield  {title} {\enquote {\bibinfo {title} {{Universal scaling of active
  nematic turbulence}},}\ }\href {\doibase 10.1038/s41567-020-0854-4}
  {\bibfield  {journal} {\bibinfo  {journal} {Nat. Phys.}\ }\textbf {\bibinfo
  {volume} {16}},\ \bibinfo {pages} {682} (\bibinfo {year} {2020})}\BibitemShut
  {NoStop}%
\bibitem [{\citenamefont {Alert}\ \emph {et~al.}(2022)\citenamefont {Alert},
  \citenamefont {Casademunt},\ and\ \citenamefont {Joanny}}]{alert2022}%
  \BibitemOpen
  \bibfield  {author} {\bibinfo {author} {\bibfnamefont {R.}~\bibnamefont
  {Alert}}, \bibinfo {author} {\bibfnamefont {J.}~\bibnamefont {Casademunt}}, \
  and\ \bibinfo {author} {\bibfnamefont {J.-F.}\ \bibnamefont {Joanny}},\
  }\bibfield  {title} {\enquote {\bibinfo {title} {{Active turbulence}},}\
  }\href {\doibase 10.1146/annurev-conmatphys-082321-035957} {\bibfield
  {journal} {\bibinfo  {journal} {Annu. Rev. Condens. Matter Phys.}\ }\textbf
  {\bibinfo {volume} {13}},\ \bibinfo {pages} {143} (\bibinfo {year}
  {2022})}\BibitemShut {NoStop}%
\bibitem [{\citenamefont {Tiribocchi}\ \emph {et~al.}(2015)\citenamefont
  {Tiribocchi}, \citenamefont {Wittkowski}, \citenamefont {Marenduzzo},\ and\
  \citenamefont {Cates}}]{tiribocchi2015}%
  \BibitemOpen
  \bibfield  {author} {\bibinfo {author} {\bibfnamefont {A.}~\bibnamefont
  {Tiribocchi}}, \bibinfo {author} {\bibfnamefont {R.}~\bibnamefont
  {Wittkowski}}, \bibinfo {author} {\bibfnamefont {D.}~\bibnamefont
  {Marenduzzo}}, \ and\ \bibinfo {author} {\bibfnamefont {M.~E.}\ \bibnamefont
  {Cates}},\ }\bibfield  {title} {\enquote {\bibinfo {title} {{Active Model H:
  Scalar active matter in a momentum-conserving fluid}},}\ }\href {\doibase
  10.1103/PhysRevLett.115.188302} {\bibfield  {journal} {\bibinfo  {journal}
  {Phys. Rev. Lett.}\ }\textbf {\bibinfo {volume} {115}},\ \bibinfo {pages}
  {188302} (\bibinfo {year} {2015})}\BibitemShut {NoStop}%
\bibitem [{\citenamefont {Padhan}\ \emph {et~al.}(2024)\citenamefont {Padhan},
  \citenamefont {Kiran},\ and\ \citenamefont {Pandit}}]{padhan2024}%
  \BibitemOpen
  \bibfield  {author} {\bibinfo {author} {\bibfnamefont {N.~B.}\ \bibnamefont
  {Padhan}}, \bibinfo {author} {\bibfnamefont {K.~V.}\ \bibnamefont {Kiran}}, \
  and\ \bibinfo {author} {\bibfnamefont {R.}~\bibnamefont {Pandit}},\
  }\bibfield  {title} {\enquote {\bibinfo {title} {{Novel turbulence and
  coarsening arrest in active-scalar fluids}},}\ }\href {\doibase
  10.1039/D4SM00163J} {\bibfield  {journal} {\bibinfo  {journal} {Soft Matter}\
  }\textbf {\bibinfo {volume} {20}},\ \bibinfo {pages} {3620} (\bibinfo {year}
  {2024})}\BibitemShut {NoStop}%
\bibitem [{\citenamefont {Yuan}\ and\ \citenamefont
  {Tanaka}(2024)}]{yuan2024colloid}%
  \BibitemOpen
  \bibfield  {author} {\bibinfo {author} {\bibfnamefont {Jiaxing}\ \bibnamefont
  {Yuan}}\ and\ \bibinfo {author} {\bibfnamefont {Hajime}\ \bibnamefont
  {Tanaka}},\ }\bibfield  {title} {\enquote {\bibinfo {title} {Colloid phase
  separation dynamics driven by chiral turbulent flows},}\ }\href {\doibase
  https://journals.aps.org/prresearch/abstract/10.1103/PhysRevResearch.6.023186}
  {\bibfield  {journal} {\bibinfo  {journal} {Phys. Rev. Res.}\ }\textbf
  {\bibinfo {volume} {6}},\ \bibinfo {pages} {023186} (\bibinfo {year}
  {2024})}\BibitemShut {NoStop}%
\bibitem [{\citenamefont {Doostmohammadi}\ \emph {et~al.}(2017)\citenamefont
  {Doostmohammadi}, \citenamefont {Shendruk}, \citenamefont {Thijssen},\ and\
  \citenamefont {Yeomans}}]{doostmohammadi2017onset}%
  \BibitemOpen
  \bibfield  {author} {\bibinfo {author} {\bibfnamefont {Amin}\ \bibnamefont
  {Doostmohammadi}}, \bibinfo {author} {\bibfnamefont {Tyler~N.}\ \bibnamefont
  {Shendruk}}, \bibinfo {author} {\bibfnamefont {Kristian}\ \bibnamefont
  {Thijssen}}, \ and\ \bibinfo {author} {\bibfnamefont {Julia~M.}\ \bibnamefont
  {Yeomans}},\ }\bibfield  {title} {\enquote {\bibinfo {title} {Onset of
  meso-scale turbulence in active nematics},}\ }\href {\doibase
  10.1038/ncomms15326} {\bibfield  {journal} {\bibinfo  {journal} {Nat.
  Commun.}\ }\textbf {\bibinfo {volume} {8}},\ \bibinfo {pages} {15326}
  (\bibinfo {year} {2017})}\BibitemShut {NoStop}%
\bibitem [{\citenamefont {James}\ \emph {et~al.}(2018)\citenamefont {James},
  \citenamefont {Bos},\ and\ \citenamefont {Wilczek}}]{james2018turbulence}%
  \BibitemOpen
  \bibfield  {author} {\bibinfo {author} {\bibfnamefont {Martin}\ \bibnamefont
  {James}}, \bibinfo {author} {\bibfnamefont {Wouter J.~T.}\ \bibnamefont
  {Bos}}, \ and\ \bibinfo {author} {\bibfnamefont {Michael}\ \bibnamefont
  {Wilczek}},\ }\bibfield  {title} {\enquote {\bibinfo {title} {Turbulence and
  turbulent pattern formation in a minimal model for active fluids},}\ }\href
  {\doibase 10.1103/PhysRevFluids.3.061101} {\bibfield  {journal} {\bibinfo
  {journal} {Phys. Rev. Fluids}\ }\textbf {\bibinfo {volume} {3}},\ \bibinfo
  {pages} {061101(R)} (\bibinfo {year} {2018})}\BibitemShut {NoStop}%
\bibitem [{\citenamefont {Frisch}(1995)}]{frisch1995}%
  \BibitemOpen
  \bibfield  {author} {\bibinfo {author} {\bibfnamefont {U.}~\bibnamefont
  {Frisch}},\ }\href@noop {} {\emph {\bibinfo {title} {Turbulence: The Legacy
  of A. N. Kolmogorov}}}\ (\bibinfo  {publisher} {Cambridge University Press},\
  \bibinfo {address} {Cambridge},\ \bibinfo {year} {1995})\BibitemShut
  {NoStop}%
\bibitem [{\citenamefont {Alexakis}\ and\ \citenamefont
  {Biferale}(2018)}]{alexakis2018}%
  \BibitemOpen
  \bibfield  {author} {\bibinfo {author} {\bibfnamefont {A.}~\bibnamefont
  {Alexakis}}\ and\ \bibinfo {author} {\bibfnamefont {L.}~\bibnamefont
  {Biferale}},\ }\bibfield  {title} {\enquote {\bibinfo {title} {Cascades and
  transitions in turbulent flows},}\ }\href@noop {} {\bibfield  {journal}
  {\bibinfo  {journal} {Phys. Rep.}\ }\textbf {\bibinfo {volume} {767--769}},\
  \bibinfo {pages} {1} (\bibinfo {year} {2018})}\BibitemShut {NoStop}%
\bibitem [{\citenamefont {Kolmogorov}(1941)}]{kolmogorov1941}%
  \BibitemOpen
  \bibfield  {author} {\bibinfo {author} {\bibfnamefont {A.~N.}\ \bibnamefont
  {Kolmogorov}},\ }\bibfield  {title} {\enquote {\bibinfo {title} {The local
  structure of turbulence in incompressible viscous fluid for very large
  {Reynolds} numbers},}\ }\href@noop {} {\bibfield  {journal} {\bibinfo
  {journal} {Dokl. Akad. Nauk SSSR}\ }\textbf {\bibinfo {volume} {30}},\
  \bibinfo {pages} {301} (\bibinfo {year} {1941})}\BibitemShut {NoStop}%
\bibitem [{\citenamefont {S\l{}omka}\ and\ \citenamefont
  {Dunkel}(2017)}]{slomka2017}%
  \BibitemOpen
  \bibfield  {author} {\bibinfo {author} {\bibfnamefont {J.}~\bibnamefont
  {S\l{}omka}}\ and\ \bibinfo {author} {\bibfnamefont {J.}~\bibnamefont
  {Dunkel}},\ }\bibfield  {title} {\enquote {\bibinfo {title} {{Spontaneous
  mirror-symmetry breaking induces inverse energy cascade in 3D active
  fluids}},}\ }\href {\doibase 10.1073/pnas.1614721114} {\bibfield  {journal}
  {\bibinfo  {journal} {Proc. Natl. Acad. Sci. U.S.A.}\ }\textbf {\bibinfo
  {volume} {114}},\ \bibinfo {pages} {2119} (\bibinfo {year}
  {2017})}\BibitemShut {NoStop}%
\bibitem [{\citenamefont {Mukherjee}\ \emph {et~al.}(2023)\citenamefont
  {Mukherjee}, \citenamefont {Singh}, \citenamefont {James},\ and\
  \citenamefont {Ray}}]{mukherjee2023}%
  \BibitemOpen
  \bibfield  {author} {\bibinfo {author} {\bibfnamefont {S.}~\bibnamefont
  {Mukherjee}}, \bibinfo {author} {\bibfnamefont {R.~K.}\ \bibnamefont
  {Singh}}, \bibinfo {author} {\bibfnamefont {M.}~\bibnamefont {James}}, \ and\
  \bibinfo {author} {\bibfnamefont {S.~S.}\ \bibnamefont {Ray}},\ }\bibfield
  {title} {\enquote {\bibinfo {title} {{Intermittency, fluctuations and maximal
  chaos in an emergent universal state of active turbulence}},}\ }\href
  {\doibase 10.1038/s41567-023-01990-z} {\bibfield  {journal} {\bibinfo
  {journal} {Nat. Phys.}\ }\textbf {\bibinfo {volume} {19}},\ \bibinfo {pages}
  {891} (\bibinfo {year} {2023})}\BibitemShut {NoStop}%
\bibitem [{\citenamefont {Perlekar}\ \emph {et~al.}(2014)\citenamefont
  {Perlekar}, \citenamefont {Benzi}, \citenamefont {Clercx}, \citenamefont
  {Nelson},\ and\ \citenamefont {Toschi}}]{perlekar2014}%
  \BibitemOpen
  \bibfield  {author} {\bibinfo {author} {\bibfnamefont {P.}~\bibnamefont
  {Perlekar}}, \bibinfo {author} {\bibfnamefont {R.}~\bibnamefont {Benzi}},
  \bibinfo {author} {\bibfnamefont {H.~J.~H.}\ \bibnamefont {Clercx}}, \bibinfo
  {author} {\bibfnamefont {D.~R.}\ \bibnamefont {Nelson}}, \ and\ \bibinfo
  {author} {\bibfnamefont {F.}~\bibnamefont {Toschi}},\ }\bibfield  {title}
  {\enquote {\bibinfo {title} {Spinodal decomposition in homogeneous and
  isotropic turbulence},}\ }\href@noop {} {\bibfield  {journal} {\bibinfo
  {journal} {Phys. Rev. Lett.}\ }\textbf {\bibinfo {volume} {112}},\ \bibinfo
  {pages} {014502} (\bibinfo {year} {2014})}\BibitemShut {NoStop}%
\bibitem [{\citenamefont {Perlekar}(2019)}]{perlekar2019}%
  \BibitemOpen
  \bibfield  {author} {\bibinfo {author} {\bibfnamefont {P.}~\bibnamefont
  {Perlekar}},\ }\bibfield  {title} {\enquote {\bibinfo {title} {Kinetic energy
  spectra and flux in turbulent phase-separating symmetric binary-fluid
  mixtures},}\ }\href@noop {} {\bibfield  {journal} {\bibinfo  {journal} {J.
  Fluid Mech.}\ }\textbf {\bibinfo {volume} {873}},\ \bibinfo {pages} {459}
  (\bibinfo {year} {2019})}\BibitemShut {NoStop}%
\bibitem [{\citenamefont {Crialesi-Esposito}\ \emph {et~al.}(2022)\citenamefont
  {Crialesi-Esposito}, \citenamefont {Rosti}, \citenamefont {Chibbaro},\ and\
  \citenamefont {Brandt}}]{crialesi2022}%
  \BibitemOpen
  \bibfield  {author} {\bibinfo {author} {\bibfnamefont {M.}~\bibnamefont
  {Crialesi-Esposito}}, \bibinfo {author} {\bibfnamefont {M.~E.}\ \bibnamefont
  {Rosti}}, \bibinfo {author} {\bibfnamefont {S.}~\bibnamefont {Chibbaro}}, \
  and\ \bibinfo {author} {\bibfnamefont {L.}~\bibnamefont {Brandt}},\
  }\bibfield  {title} {\enquote {\bibinfo {title} {Modulation of homogeneous
  and isotropic turbulence in emulsions},}\ }\href@noop {} {\bibfield
  {journal} {\bibinfo  {journal} {J. Fluid Mech.}\ }\textbf {\bibinfo {volume}
  {940}},\ \bibinfo {pages} {A19} (\bibinfo {year} {2022})}\BibitemShut
  {NoStop}%
\bibitem [{\citenamefont {Pan}\ and\ \citenamefont {Banerjee}(2026)}]{pan2026}%
  \BibitemOpen
  \bibfield  {author} {\bibinfo {author} {\bibfnamefont {N.}~\bibnamefont
  {Pan}}\ and\ \bibinfo {author} {\bibfnamefont {S.}~\bibnamefont {Banerjee}},\
  }\href {https://arxiv.org/abs/2603.12143} {\enquote {\bibinfo {title} {{Exact
  scaling laws in isotropic binary fluid turbulence}},}\ }\bibinfo
  {howpublished} {arXiv:2603.12143} (\bibinfo {year} {2026})\BibitemShut
  {NoStop}%
\bibitem [{sup()}]{supplemental}%
  \BibitemOpen
  \href@noop {} {}\bibinfo {note} {See Supplemental Material for the
  dimensional equations and nondimensionalization, the droplet Reynolds-number
  calculation, the derivation of vorticity dynamics, the global and spectral
  energy budgets, and parameter and finite-size robustness of the inverse
  cascade.}\BibitemShut {Stop}%
\bibitem [{\citenamefont {Tanaka}(1995)}]{tanaka1995}%
  \BibitemOpen
  \bibfield  {author} {\bibinfo {author} {\bibfnamefont {H.}~\bibnamefont
  {Tanaka}},\ }\bibfield  {title} {\enquote {\bibinfo {title} {{Hydrodynamic
  interface quench effects on spinodal decomposition for symmetric binary fluid
  mixtures}},}\ }\href {\doibase 10.1103/PhysRevE.51.1313} {\bibfield
  {journal} {\bibinfo  {journal} {Phys. Rev. E}\ }\textbf {\bibinfo {volume}
  {51}},\ \bibinfo {pages} {1313} (\bibinfo {year} {1995})}\BibitemShut
  {NoStop}%
\bibitem [{\citenamefont {Li}\ \emph {et~al.}(2026)\citenamefont {Li},
  \citenamefont {Yu}, \citenamefont {Duan}, \citenamefont {Yang}, \citenamefont
  {Zeng},\ and\ \citenamefont {Li}}]{li2026morphogenesis}%
  \BibitemOpen
  \bibfield  {author} {\bibinfo {author} {\bibfnamefont {J.}~\bibnamefont
  {Li}}, \bibinfo {author} {\bibfnamefont {H.}~\bibnamefont {Yu}}, \bibinfo
  {author} {\bibfnamefont {Y.}~\bibnamefont {Duan}}, \bibinfo {author}
  {\bibfnamefont {B.}~\bibnamefont {Yang}}, \bibinfo {author} {\bibfnamefont
  {X.}~\bibnamefont {Zeng}}, \ and\ \bibinfo {author} {\bibfnamefont
  {Y.}~\bibnamefont {Li}},\ }\href {\doibase 10.64898/2026.08.16.745086}
  {\enquote {\bibinfo {title} {{Chemically programmed multistage morphogenesis
  in coacervate microdroplets}},}\ }\bibinfo {howpublished}
  {bioRxiv:2026.08.16.745086} (\bibinfo {year} {2026})\BibitemShut {NoStop}%
\bibitem [{\citenamefont {Hunt}\ \emph {et~al.}(1988)\citenamefont {Hunt},
  \citenamefont {Wray},\ and\ \citenamefont {Moin}}]{hunt1988}%
  \BibitemOpen
  \bibfield  {author} {\bibinfo {author} {\bibfnamefont {J.~C.~R.}\
  \bibnamefont {Hunt}}, \bibinfo {author} {\bibfnamefont {A.~A.}\ \bibnamefont
  {Wray}}, \ and\ \bibinfo {author} {\bibfnamefont {P.}~\bibnamefont {Moin}},\
  }\bibfield  {title} {\enquote {\bibinfo {title} {Eddies, streams, and
  convergence zones in turbulent flows},}\ }in\ \href@noop {} {\emph {\bibinfo
  {booktitle} {Proceedings of the Summer Program 1988}}}\ (\bibinfo
  {publisher} {Center for Turbulence Research, Stanford},\ \bibinfo {year}
  {1988})\ p.\ \bibinfo {pages} {193}\BibitemShut {NoStop}%
\bibitem [{\citenamefont {Ranft}\ \emph {et~al.}(2010)\citenamefont {Ranft},
  \citenamefont {Basan}, \citenamefont {Elgeti}, \citenamefont {Joanny},
  \citenamefont {Prost},\ and\ \citenamefont {J\"ulicher}}]{ranft2010}%
  \BibitemOpen
  \bibfield  {author} {\bibinfo {author} {\bibfnamefont {J.}~\bibnamefont
  {Ranft}}, \bibinfo {author} {\bibfnamefont {M.}~\bibnamefont {Basan}},
  \bibinfo {author} {\bibfnamefont {J.}~\bibnamefont {Elgeti}}, \bibinfo
  {author} {\bibfnamefont {J.-F.}\ \bibnamefont {Joanny}}, \bibinfo {author}
  {\bibfnamefont {J.}~\bibnamefont {Prost}}, \ and\ \bibinfo {author}
  {\bibfnamefont {F.}~\bibnamefont {J\"ulicher}},\ }\bibfield  {title}
  {\enquote {\bibinfo {title} {{Fluidization of tissues by cell division and
  apoptosis}},}\ }\href {\doibase 10.1073/pnas.1011086107} {\bibfield
  {journal} {\bibinfo  {journal} {Proc. Natl. Acad. Sci. U.S.A.}\ }\textbf
  {\bibinfo {volume} {107}},\ \bibinfo {pages} {20863} (\bibinfo {year}
  {2010})}\BibitemShut {NoStop}%
\bibitem [{\citenamefont {Heisenberg}\ and\ \citenamefont
  {Bella\"iche}(2013)}]{heisenberg2013}%
  \BibitemOpen
  \bibfield  {author} {\bibinfo {author} {\bibfnamefont {C.-P.}\ \bibnamefont
  {Heisenberg}}\ and\ \bibinfo {author} {\bibfnamefont {Y.}~\bibnamefont
  {Bella\"iche}},\ }\bibfield  {title} {\enquote {\bibinfo {title} {{Forces in
  tissue morphogenesis and patterning}},}\ }\href {\doibase
  10.1016/j.cell.2013.05.008} {\bibfield  {journal} {\bibinfo  {journal}
  {Cell}\ }\textbf {\bibinfo {volume} {153}},\ \bibinfo {pages} {948} (\bibinfo
  {year} {2013})}\BibitemShut {NoStop}%
\bibitem [{\citenamefont {Alert}\ and\ \citenamefont
  {Trepat}(2020)}]{alert2020migration}%
  \BibitemOpen
  \bibfield  {author} {\bibinfo {author} {\bibfnamefont {R.}~\bibnamefont
  {Alert}}\ and\ \bibinfo {author} {\bibfnamefont {X.}~\bibnamefont {Trepat}},\
  }\bibfield  {title} {\enquote {\bibinfo {title} {{Physical models of
  collective cell migration}},}\ }\href {\doibase
  10.1146/annurev-conmatphys-031218-013516} {\bibfield  {journal} {\bibinfo
  {journal} {Annu. Rev. Condens. Matter Phys.}\ }\textbf {\bibinfo {volume}
  {11}},\ \bibinfo {pages} {77} (\bibinfo {year} {2020})}\BibitemShut {NoStop}%
\end{thebibliography}
\end{document}